\documentclass[aps,preprint,superscriptaddress,prb]{revtex4-2}
\usepackage{amsmath,amsthm,amssymb,amsfonts}
\usepackage{siunitx}
\usepackage{color}
\usepackage{hyperref}
\usepackage{diagbox}
\usepackage{graphicx}
\usepackage{textcomp}
\usepackage{gensymb}
\hypersetup{colorlinks=true,linkcolor=blue,anchorcolor=blue,citecolor=blue}

\usepackage{listings}
\usepackage{xcolor}
\usepackage{multirow}

\begin{document}

\title{\textbf{phono3py-gpu: GPU-accelerated phonon thermal transport for materials screening and complex crystals}}

\author{Denan Li}
\affiliation{Department of Physics, School of Science, Westlake University, Hangzhou 310030, China}

\author{Shi Liu}
\email{liushi@westlake.edu.cn}
\affiliation{Department of Physics, School of Science, Westlake University, Hangzhou 310030, China}
\affiliation{Institute of Natural Sciences, Westlake Institute for Advanced Study, Hangzhou 310024, China}

\begin{abstract}
Predictive modeling of lattice thermal conductivity is important for advancing energy-conversion technologies, electronics cooling, and thermal insulation. As machine-learning interatomic potentials have drastically accelerated the evaluation of interatomic force constants, the primary computational bottleneck has shifted to solving the phonon transport equations themselves. Here, we present \texttt{phono3py-gpu}, a drop-in GPU plugin for \texttt{phono3py} that accelerates Boltzmann and Wigner thermal transport. Its adaptive execution engine combines wave-vector-triplet batching to maximize utilization on small unit cells, phonon-branch blocking to bound device memory on large cells, and dynamic multi-GPU $\mathbf{q}$-point scheduling. Benchmarks across over 100 materials demonstrate order-of-magnitude speedups over multi-core CPUs while preserving high numerical fidelity. 
To demonstrate its capability on complex crystals, we accelerate Wigner transport calculations for oligoacene molecular crystals up to 72 atoms by more than 12$\times$ over a 64-core CPU. For 160-atom chemically disordered Pb(Zr$_{1-x}$Ti$_x$)O$_3$ (PZT) supercells, explicit configuration- and temperature-resolved calculations complete in under 35~min per structure at 300~K.
WTE calculations on 320-atom supercells, which would otherwise be prohibitive on CPUs, become cost-effective on a single GPU.
Our configuration-averaged thermal conductivities reproduce experimental compositional trends and reveal a crossover from crystalline, population-dominated transport in PbTiO$_3$ to coherence-dominated, nearly temperature-independent heat conduction across $x \le 0.75$, governed by the propagation-tunneling-invariant mechanism. By integrating memory-efficient GPU acceleration directly into the standard \texttt{phono3py} workflow, this plugin makes both large-scale thermal-conductivity screening and transport calculations for complex crystals routine.
\end{abstract}

\maketitle
\clearpage

\section{Introduction}
Accurate prediction of lattice thermal conductivity ($\boldsymbol\kappa$) is essential for designing materials for thermal management, thermoelectrics, and thermal barrier coatings, as it links microscopic interatomic interactions to macroscopic heat transport. In first-principles calculations, $\boldsymbol\kappa$ is commonly determined by solving phonon transport equations in which heat-carrying vibrational modes are limited primarily by anharmonic three-phonon scattering~\cite{peierls29p1055,broido07p231922}. Evaluating the underlying phonon dispersions and three-phonon scattering rates requires second-order harmonic (FC2) and third-order anharmonic (FC3) interatomic force constants, a workflow made routine by open-source codes such as \texttt{phono3py}~\cite{togo15p1,togo15p094306,togo23p353001}. While generating FC2 and especially FC3 via density functional theory (DFT) traditionally dominated the computational cost, machine-learning interatomic potentials (MLIPs)~\cite{behler07p146401,zhang18p143001,batatia22p11423}, particularly atomistic foundation models~\cite{chen22p718,deng23p1031,batatia25p184110,yang24p04967,li26p02419,li26p19041}, now enable rapid force-constant evaluation across diverse chemistries. Consequently, the computational bottleneck has shifted from force-constant generation to the three-phonon transport calculation itself.

Evaluating three-phonon scattering from FC3 remains computationally expensive because its cost grows steeply with both reciprocal-space sampling density and unit-cell size. For each irreducible wave vector \(\mathbf{q}\) on a dense \(\mathbf{q}\)-mesh, the solver loops over many momentum-conserving triplets \((\mathbf{q}, \mathbf{q}', \mathbf{q}'')\). In a crystal with \(N_b = 3N_{\text{at}}\) vibrational branches, each triplet involves \(N_b^3\) possible phonon-branch combinations \((s, s', s'')\). Computing their scattering strengths requires Fourier transforming FC3 into an \(N_b \times N_b \times N_b\) reciprocal-space array and transforming it from atomic displacements into phonon modes through three sequential matrix multiplications with the \(N_b \times N_b\) phonon eigenvector matrices. This procedure incurs \(\mathcal{O}(N_b^4)\) floating-point operations and requires \(\mathcal{O}(N_b^3)\) intermediate memory per triplet. Under the relaxation-time approximation (RTA), these scattering strengths are combined with energy-conservation weights to obtain mode linewidths, whereas direct solutions of the linearized Boltzmann transport equation (LBTE) assemble all coupled mode-to-mode scattering rates into a large collision matrix that must be diagonalized~\cite{chaput13p265506}. Moreover, crystals with crowded vibrational spectra often require the Wigner transport equation (WTE) to capture interband coherence \((\boldsymbol{\kappa}_{\mathrm{C}})\) alongside phonon population transport \((\boldsymbol{\kappa}_{\mathrm{P}})\)~\cite{simoncelli19p809,simoncelli22p041011}. The WTE inherits the full three-phonon scattering cost and additionally requires the evaluation of off-diagonal velocity-operator elements across branch pairs at every \(\mathbf{q}\) point. Consequently, the practical bottleneck varies with system size. For small unit cells, the cost is driven primarily by dense \(\mathbf{q}\)-meshes, which is particularly relevant for high-throughput calculations of thermal conductivity, such as workflows in Matbench Discovery~\cite{riebesell25p836,pota26p76391}. For large complex crystals, such as molecular semiconductors (e.g., oligoacenes) and chemically disordered oxide supercells, the steep \(\mathcal{O}(N_b^4)\) runtime and \(\mathcal{O}(N_b^3)\) memory scaling per structure dominate, and these costs are multiplied further when multiple disordered configurations are sampled.

Three-phonon transport calculations are naturally well suited for parallel computing and GPU acceleration. Scattering contributions from different $\mathbf{q}$ points, triplets $(\mathbf{q}, \mathbf{q}', \mathbf{q}'')$, and phonon-branch combinations can all be evaluated independently. Meanwhile, the most time-consuming steps, including Fourier-transforming FC3, performing sequential matrix multiplications to project onto phonon modes, and diagonalizing the collision matrix, are dense matrix operations that GPUs are designed to execute efficiently. However, achieving high GPU efficiency across different materials requires adjusting the parallelization strategy to the unit-cell size. For small unit cells ($N_b$ small), individual triplets involve matrices too small to fully utilize a GPU and suffer from kernel-launch overhead. Conversely, for large unit cells, even a single triplet provides enough work to utilize the GPU, but its $\mathcal{O}(N_b^3)$ intermediate arrays can quickly exceed GPU memory. Although recent GPU transport codes, including Phoebe, FourPhonon\_GPU, and Phono3GPU~\cite{cepellotti22p035003,guo26p103491,jo26p33912}, demonstrate the strong potential of GPU acceleration, existing tools either operate as standalone packages outside the \texttt{phono3py} workflow or focus on specific scattering processes.
Users in the \texttt{phono3py} community therefore still lack an easy-to-use, drop-in GPU backend that works seamlessly with existing workflows.

Here we introduce \texttt{phono3py-gpu}, a drop-in GPU plugin that is fully compatible with existing \texttt{phono3py} workflows and accelerates both high-throughput screening and complex-crystal thermal-transport calculations. Its execution engine automatically adapts to unit-cell size and available GPU memory. Specifically, it uses triplet batching to maximize GPU utilization on small cells, phonon-branch blocking to limit intermediate memory on large cells, and dynamic $\mathbf{q}$-point scheduling to balance workloads across multiple GPUs. Benchmarks on a single NVIDIA A100 GPU show that \texttt{phono3py-gpu} achieves speedups of up to 13.6$\times$ over a 64-core CPU baseline while reproducing CPU reference results to high numerical precision. We first validate its accuracy and efficiency through high-throughput thermal-conductivity screening of 103 materials from Matbench Discovery. Subsequent applications demonstrate its capabilities on two large, complex systems: Wigner transport in four oligoacene molecular crystals with up to 72 atoms per unit cell, and explicit configuration and temperature sampling in 160-atom Pb(Zr$_{1-x}$Ti$_x$)O$_3$ supercells. 
Even for the 320-atom supercells on a $5^3$ mesh, a WTE caluclaiton completes in under 90 min on a single A100 GPU, compared to an estimated 1000~h of 64-core CPU time.
We believe these features make routine, memory-efficient GPU thermal-transport calculations directly accessible within the standard \texttt{phono3py} ecosystem.

\section{Implementation}
\begin{figure}[htbp]
\centering
\includegraphics[width=\textwidth]{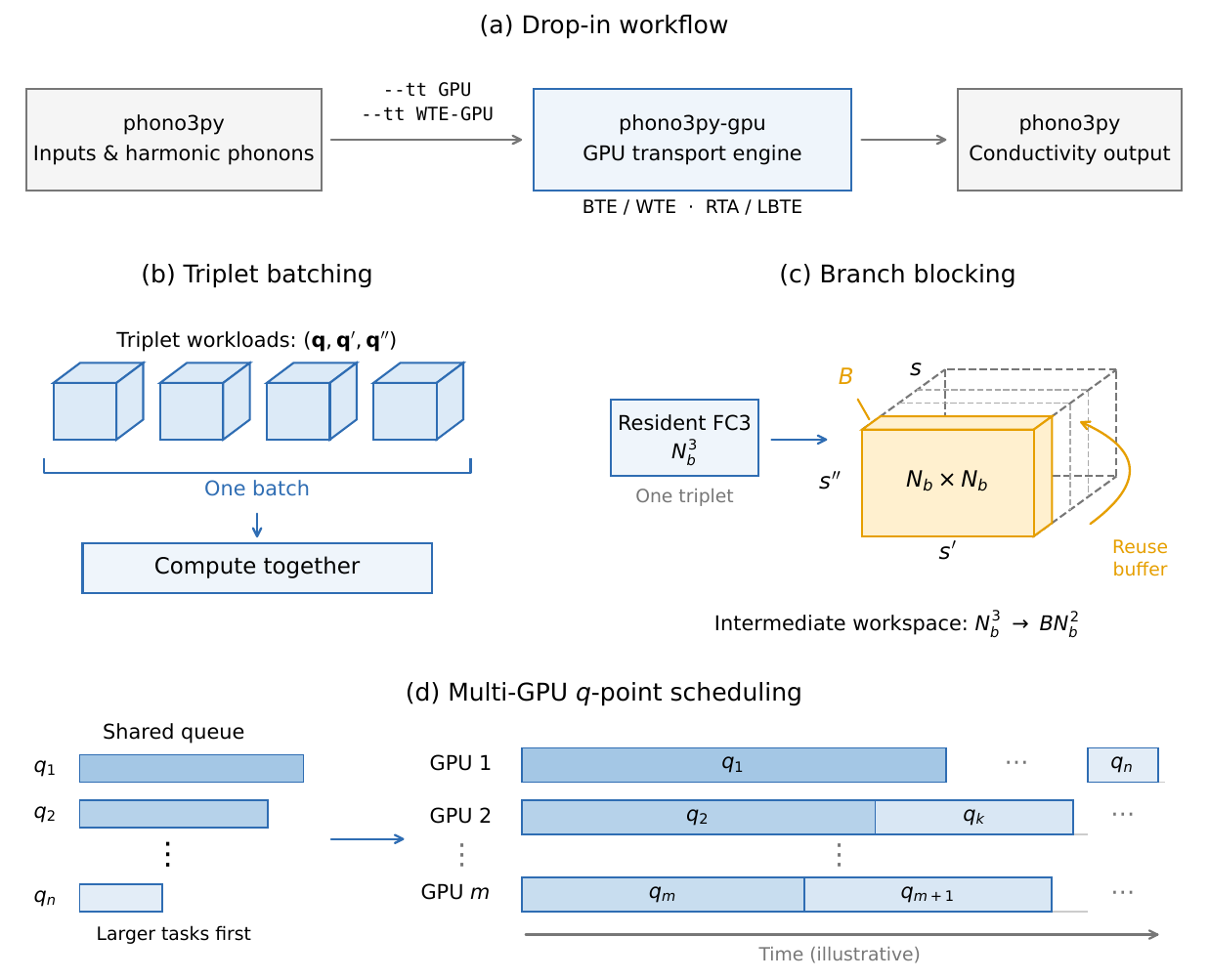}
\caption{\textbf{Architecture and execution strategies of \texttt{phono3py-gpu}.} (a)~Drop-in workflow connecting standard \texttt{phono3py} inputs and conductivity outputs to the GPU transport engine for BTE/WTE and RTA/LBTE calculations. (b)~Triplet batching, which groups multiple wave-vector triplets (and initial $\mathbf{q}$ points for small cells) to compute together on a single GPU. (c)~Branch blocking for memory-limited cases, holding one reciprocal-space FC3 tensor at a time while stepping through the initial branch $s$ in blocks of size $B$ and reusing a single $B \times N_b \times N_b$ working array. (d)~Dynamic multi-GPU scheduling, where irreducible $\mathbf{q}$-point tasks are ordered by estimated workload and dispatched from a shared queue to available GPUs.}
\label{fig:arch}
\end{figure}

\texttt{phono3py-gpu} registers automatically through \texttt{phono3py}'s conductivity entry point, allowing users to reuse existing inputs, force-constant files, and post-processing scripts without modification (Fig.~\ref{fig:arch}a). GPU acceleration is enabled through a single transport-type option from either the command line or the Python API:

\begin{center}
\begin{minipage}{0.85\linewidth}
\begin{lstlisting}[language=bash]
# Command Line Interface (--tt GPU for BTE; --lbte for direct)
phono3py --br --tt WTE-GPU ...

# Python API
ph3.run_thermal_conductivity(transport_type="WTE-GPU", ...)
\end{lstlisting}
\end{minipage}
\end{center}

Within this architecture, \texttt{phono3py} handles crystal symmetry, reciprocal-space meshes, harmonic phonons, and output assembly on the CPU, while \texttt{phono3py-gpu} offloads the most computationally demanding anharmonic and linear-algebra steps to the GPU via CuPy~\cite{okuta17p16}. All four transport modes (BTE-RTA, BTE-LBTE, WTE-RTA, and WTE-LBTE) share this unified workflow. For each momentum-conserving triplet $(\mathbf q, \mathbf q', \mathbf q'')$, the GPU computes the reciprocal-space third-order force constants, projects them onto phonon modes, and evaluates the integration weights to accumulate RTA linewidths or LBTE collision-matrix rows. When requested, the diagonalization of the collision matrix (for direct LBTE) and the off-diagonal coherence terms ($\boldsymbol\kappa_{\mathrm C}$, for WTE) are also computed on the GPU before returning the results to \texttt{phono3py}.

Three-phonon scattering calculations contain three nested levels of parallelism: initial wave vectors $\mathbf{q}$, momentum-conserving triplets $(\mathbf{q}, \mathbf{q}', \mathbf{q}'')$ for each $\mathbf{q}$, and phonon-branch combinations $(s, s', s'')$ within each triplet. On a single GPU, \texttt{phono3py-gpu} automatically selects its execution strategy across these levels based on the number of branches $N_b$ and available GPU memory (Fig.~\ref{fig:arch}b and c). For small and moderate unit cells where memory permits, the plugin uses triplet batching to process multiple wave-vector triplets simultaneously (and groups multiple initial $\mathbf{q}$ points for very small cells), reducing launch overhead and keeping the GPU well utilized (Fig.~\ref{fig:arch}b). For large unit cells where GPU memory cannot hold multiple triplets at once, it processes one triplet at a time and applies branch blocking (Fig.~\ref{fig:arch}c). Specifically, it steps sequentially through the initial branch index $s$ in blocks of size $B$ and reuses a single working array across blocks, reducing peak intermediate memory from $\mathcal{O}(N_b^3)$ to $\mathcal{O}(BN_b^2)$ (a factor of $N_b/B$) while preserving sufficient GPU parallelism within each block.

In addition to single-GPU triplet batching and branch blocking, \texttt{phono3py-gpu} scales across multiple GPUs by parallelizing the workload over irreducible initial wave vectors $\mathbf{q}$, each of which can be evaluated independently. Because crystal symmetry leads to uneven triplet counts across different $\mathbf{q}$ points, assigning tasks statically would leave some GPUs idle. Instead, the plugin uses dynamic $\mathbf{q}$-point scheduling: tasks are sorted from heaviest to lightest by triplet count in a shared queue, each GPU pulls the next available task as soon as it finishes the previous one, and the results are reassembled in the original $\mathbf{q}$-point order (Fig.~\ref{fig:arch}d).
During scattering calculations, each GPU keeps a local copy of the force constants and harmonic phonon data, so devices operate without inter-GPU communication and independently apply triplet batching or branch blocking as needed.

\clearpage
\section{Computational Methods}\label{sec:compute}
CPU benchmarks were performed on Intel Xeon Max 9470C nodes using 8, 32, and 64 pinned physical cores with OpenBLAS-backed NumPy and SciPy. For each core allocation, the threading environment variables (\texttt{OMP\_NUM\_THREADS}, \texttt{OPENBLAS\_NUM\_THREADS}, and \texttt{RAYON\_NUM\_THREADS}) were set to match the number of allocated cores, with nested OpenMP parallelism disabled. GPU benchmarks were conducted primarily on NVIDIA A100-SXM4-80GB GPUs. To evaluate performance across hardware generations, additional measurements were performed on NVIDIA V100-SXM2-16GB GPUs for the high-throughput calculations and on V100-SXM2-32GB GPUs for the molecular crystals, PZT, and multi-GPU scaling tests, with three to four CPU cores allocated per job. All transport calculations were carried out in double precision (FP64) using \texttt{phono3py}~4.11.0, \texttt{phonopy}~4.11.0, CuPy~13.6.0, and CUDA~12.4.1. Identical force constants, reciprocal-space meshes, and scattering parameters were used in all CPU and GPU comparisons.

Reported runtimes correspond to the wall-clock time from the initialization of the phonon--phonon interaction to the completion of the thermal conductivity calculation, excluding Python imports, file I/O, structural relaxation, and force-constant construction. Unless stated otherwise, each timing represents the median of three independent production runs after discarding one warm-up run. Peak GPU memory was measured as the maximum device-wide memory usage sampled every 200~ms via \texttt{nvidia-smi} throughout each job to capture CUDA context and memory-allocator overhead. The material-specific simulation parameters for all benchmark systems are summarized in Table~\ref{tab:param}.

\begin{table}[htbp]
\caption{\textbf{Computational parameters of the three application benchmarks.} $N_{\text{at}}$ denotes the number of atoms in the transport cell. All listed calculations use WTE-RTA with linear tetrahedron integration. Natural-isotope scattering was included for Matbench and omitted for the molecular-crystal and PZT benchmarks.}
\begin{ruledtabular}
\begin{tabular}{ccccc}
Benchmark & $N_{\text{at}}$ & Potential & $\mathbf{q}$-mesh & Temperature (K) \\
\hline
Matbench Discovery~\cite{riebesell25p836,pota26p76391} & 2--4 & \begin{tabular}[c]{@{}c@{}}MACE-MP-0~\cite{batatia25p184110} \\ (medium)\end{tabular} & \begin{tabular}[c]{@{}c@{}}$19^3$ (70 materials); \\ $19\times19\times15$ (33)\end{tabular} & 300 \\
\hline
Naphthalene & 36 & \multirow{4}{*}{Published MTP$^*$~\cite{legenstein25p29}} & $9\times13\times9$ & \multirow{4}{*}{100--300 (25~K steps)} \\
Anthracene & 48 & & $10\times10\times8$ & \\
Tetracene & 60 & & $10\times10\times8$ & \\
Pentacene & 72 & & $9\times9\times7$ & \\
\hline
PZT$^{**}$ & 160 & \multirow{3}{*}{UniPero~\cite{wu23pL180104}} & $10\times5\times5$ & \multirow{3}{*}{200--600 (50~K steps)} \\
$\mathrm{PbTiO_3}$ ($P4mm$) & 5 & & $18^3$ & \\
$\mathrm{PbZrO_3}$ ($Pbam$) & 40 & & $12\times6\times8$ & \\
\end{tabular}
\end{ruledtabular}
\begin{flushleft}
\footnotesize
\vspace{-4pt}
$^*$Published harmonic force constants were retained, while third-order force constants were reconstructed using the authors' MTP. \\
$^{**}$Five independent disordered configurations were sampled at each mixed composition.
\end{flushleft}
\label{tab:param}
\end{table}

\clearpage
\section{Results}
After summarizing the computational setup, we present results for high-throughput thermal conductivity calculations (Sec.~\ref{sec:matbench}), as well as the WTE thermal conductivity of molecular crystals (Sec.~\ref{sec:molecular}) and chemically disordered Pb(Zr$_{1-x}$Ti$_x$)O$_3$ (PZT) solid solutions (Sec.~\ref{sec:pzt}).

\subsection{High-throughput calculations}\label{sec:matbench}
\begin{figure}[htbp]
\centering
\includegraphics[width=\textwidth]{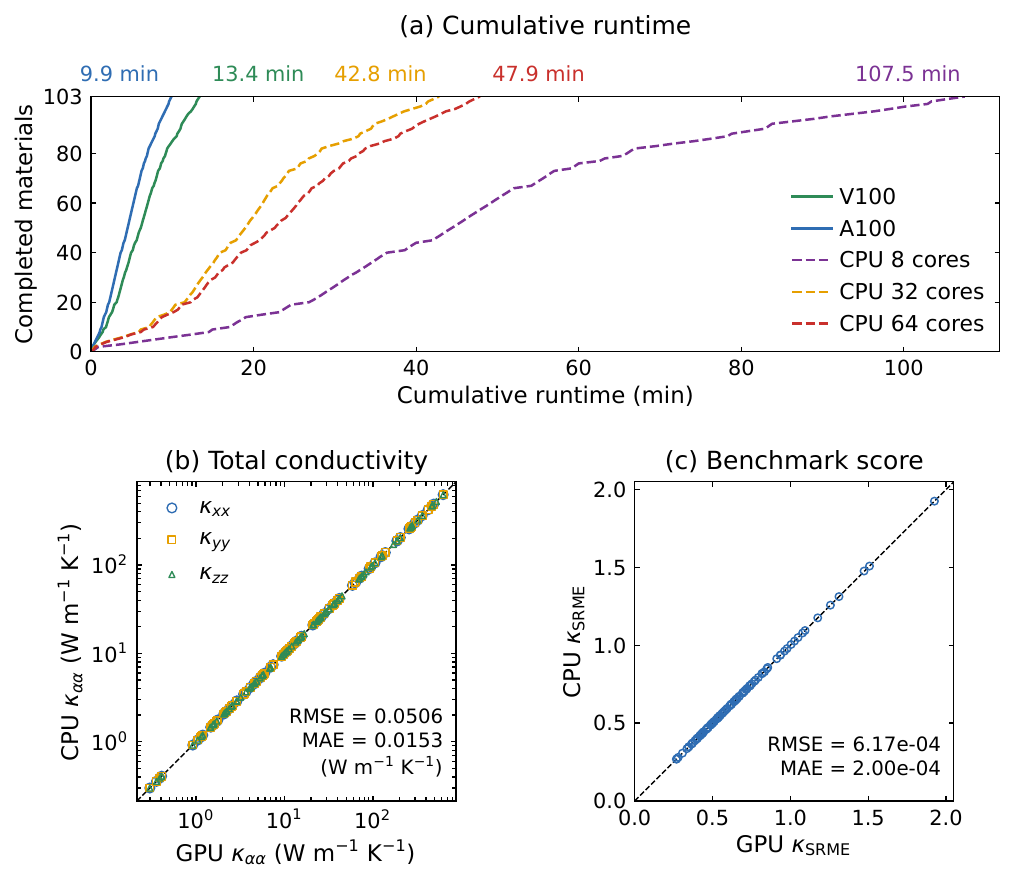}
\caption{\textbf{High-throughput runtime and numerical agreement across all 103 Matbench Discovery materials}. (a)~Cumulative runtime on GPUs versus CPUs. Parity plots comparing GPU and CPU results for (b)~all 309 diagonal thermal-conductivity components and (c)~the official $\kappa_{\text{SRME}}$ scores.}
\label{fig:matbench}
\end{figure}

To evaluate GPU performance across chemically diverse crystals, we run the Matbench Discovery thermal conductivity benchmark at 300~K~\cite{riebesell25p836,pota26p76391}. This benchmark evaluates 103 crystals from the PhononDB-PBE dataset using force constants generated with the medium-size MACE-MP-0 model~\cite{batatia25p184110}. Across all 103 structures, the cumulative runtime for the thermal-conductivity calculations decreases from 107.5~min on 8 CPU cores and 47.9~min on 64 CPU cores to 13.4~min on an NVIDIA V100 GPU and 9.9~min on an NVIDIA A100 GPU (Fig.~\ref{fig:matbench}a). On the A100 GPU, this corresponds to an overall speedup of $4.8\times$ relative to the 64-core CPU baseline, with acceleration observed for every material, ranging from $1.8\times$ to $8.1\times$ and with a median speedup of $4.2\times$.

The GPU and CPU results show excellent agreement in both thermal conductivity and benchmark score. Across all 309 diagonal conductivity components, the computed values span more than three orders of magnitude and lie tightly along the parity line (Fig.~\ref{fig:matbench}b), with a root-mean-square error (RMSE) of $0.0506~\text{W m}^{-1}\text{K}^{-1}$, and a mean absolute error (MAE) of $0.0153~\text{W m}^{-1}\text{K}^{-1}$. Comparable consistency is observed for the Matbench Discovery $\kappa_{\text{SRME}}$ metric, which measures the symmetric relative mean error of mode-resolved conductivity against DFT references to avoid error cancellation in total $\kappa$~\cite{pota26p76391}. Across all 103 materials, CPU- and GPU-computed $\kappa_{\text{SRME}}$ values agree closely (Fig.~\ref{fig:matbench}c), with $\text{RMSE} = 6.17\times10^{-4}$ and $\text{MAE} = 2.00\times10^{-4}$. 
The dataset-averaged $\kappa_{\text{SRME}}$, which is used for leaderboard ranking, changes by only $-2.68\times10^{-5}$. These results demonstrate that \texttt{phono3py-gpu} substantially improves computational efficiency in high-throughput thermal conductivity calculations across diverse crystal structures without compromising numerical fidelity.

\clearpage
\subsection{Wigner transport in molecular crystals}\label{sec:molecular}
\begin{figure}[htbp]
\centering
\includegraphics[width=0.9\textwidth]{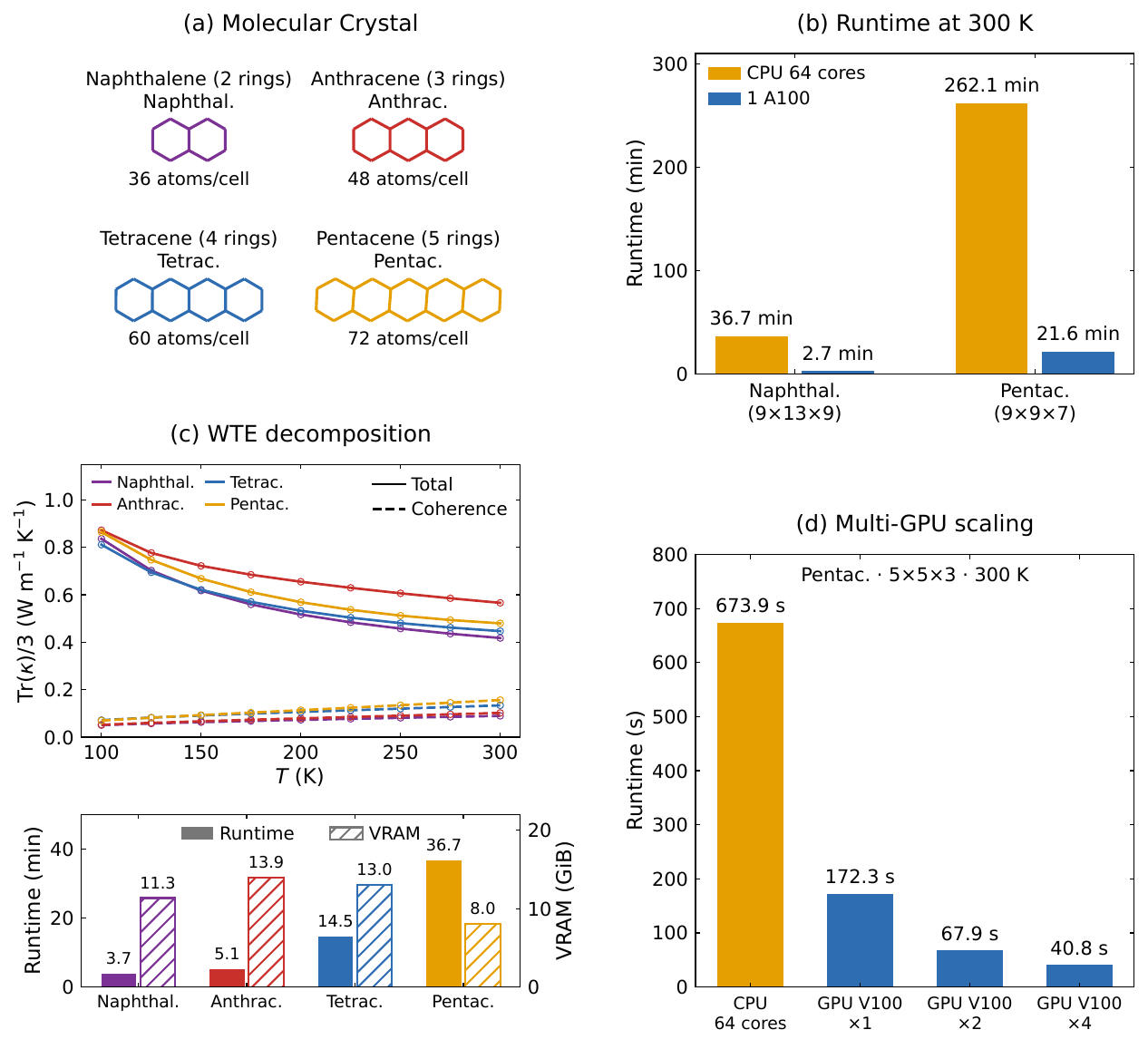}
\caption{\textbf{Wigner thermal transport and GPU performance in molecular crystalline oligoacenes.} (a)~Molecular structures and primitive-cell sizes of naphthalene, anthracene, tetracene, and pentacene. (b)~300~K WTE-RTA runtime on 64 CPU cores versus a single A100 GPU for naphthalene and pentacene. (c)~Temperature-dependent total and coherence thermal conductivity ($\mathrm{Tr}(\boldsymbol\kappa)/3$, top) alongside nine-temperature sweep runtime and peak VRAM on an A100 GPU (bottom). (d)~Multi-GPU scaling for pentacene on 1--4 V100 GPUs compared with 64 CPU cores.}
\label{fig:molecular}
\end{figure}

Molecular crystals represent a demanding benchmark for anharmonic lattice dynamics: they typically feature large, low-symmetry unit cells with complex phonon spectra, and their low thermal conductivities make wave-like interband tunneling (Wigner coherence) an essential contribution alongside particle-like phonon propagation. To evaluate WTE performance under these conditions, we benchmark four crystalline oligoacenes of increasing size: naphthalene (36 atoms), anthracene (48 atoms), tetracene (60 atoms), and pentacene (72 atoms) (Fig.~\ref{fig:molecular}a). Using published structures, harmonic force constants, and moment-tensor potentials from Legenstein et al.~\cite{legenstein25p29}, we compute the WTE thermal conductivity within the relaxation-time approximation (WTE-RTA) from 100 to 300~K on dense reciprocal-space meshes (see Sec.~\ref{sec:compute} and Table~\ref{tab:param} for details).

On these dense meshes, GPU acceleration reduces multi-hour CPU calculations to minutes (Fig.~\ref{fig:molecular}b). At 300~K, the runtime drops from 36.7~min on 64 CPU cores to 2.7~min on a single A100 GPU for naphthalene ($13.6\times$ speedup) and from 262.1~min to 21.6~min for 72-atom pentacene ($12.1\times$ speedup). Across the oligoacene series, the total thermal conductivity decreases with temperature while the Wigner coherence contribution grows, accounting for 21.5\%, 18.1\%, 30.0\%, and 32.6\% of $\mathrm{Tr}(\boldsymbol\kappa)$ at 300~K from naphthalene to pentacene (Fig.~\ref{fig:molecular}c, top), in good agreement with previous work~\cite{legenstein25p29}. These substantial coherence fractions highlight the necessity of the WTE formalism for accurately describing heat transport in organic molecular crystals. Moreover, because the temperature-independent three-phonon interaction strengths are reused across temperatures, full nine-temperature sweeps (100--300~K) complete in just 3.7, 5.1, 14.5, and 36.7~min, respectively—adding only $\sim$70\% overhead relative to the single-temperature run for pentacene.

These large-cell calculations remain well within the memory capacity of standard GPUs. Although doubling the unit-cell size from naphthalene (108 phonon branches) to pentacene (216 branches) leads to an eightfold increase in the number of three-phonon interactions per $\mathbf{q}$-triplet, the branch-blocking strategy described above effectively caps the device memory footprint, keeping peak GPU memory bounded between 8.0 and 13.9~GiB across the entire series (Fig.~\ref{fig:molecular}c, bottom; 11.3~GiB for naphthalene and 8.0~GiB for pentacene). This confirms that our memory optimizations prevent out-of-memory bottlenecks on large unit cells without sacrificing computational throughput. Figure~\ref{fig:molecular}d further demonstrates multi-GPU scaling for pentacene on a $5\times5\times3$ mesh at 300~K. Relative to the 673.9~s runtime on 64 CPU cores, the runtime decreases from 172.3~s on a single V100 GPU to 67.9~s on two GPUs and 40.8~s on four GPUs (a $16.5\times$ speedup over the CPU baseline), indicating that our multi-GPU grid-point distribution further reduces the overall runtime for large molecular crystals.

\clearpage
\subsection{Disordered solid solutions}\label{sec:pzt}
\begin{figure}[htbp]
\centering
\includegraphics[width=\textwidth]{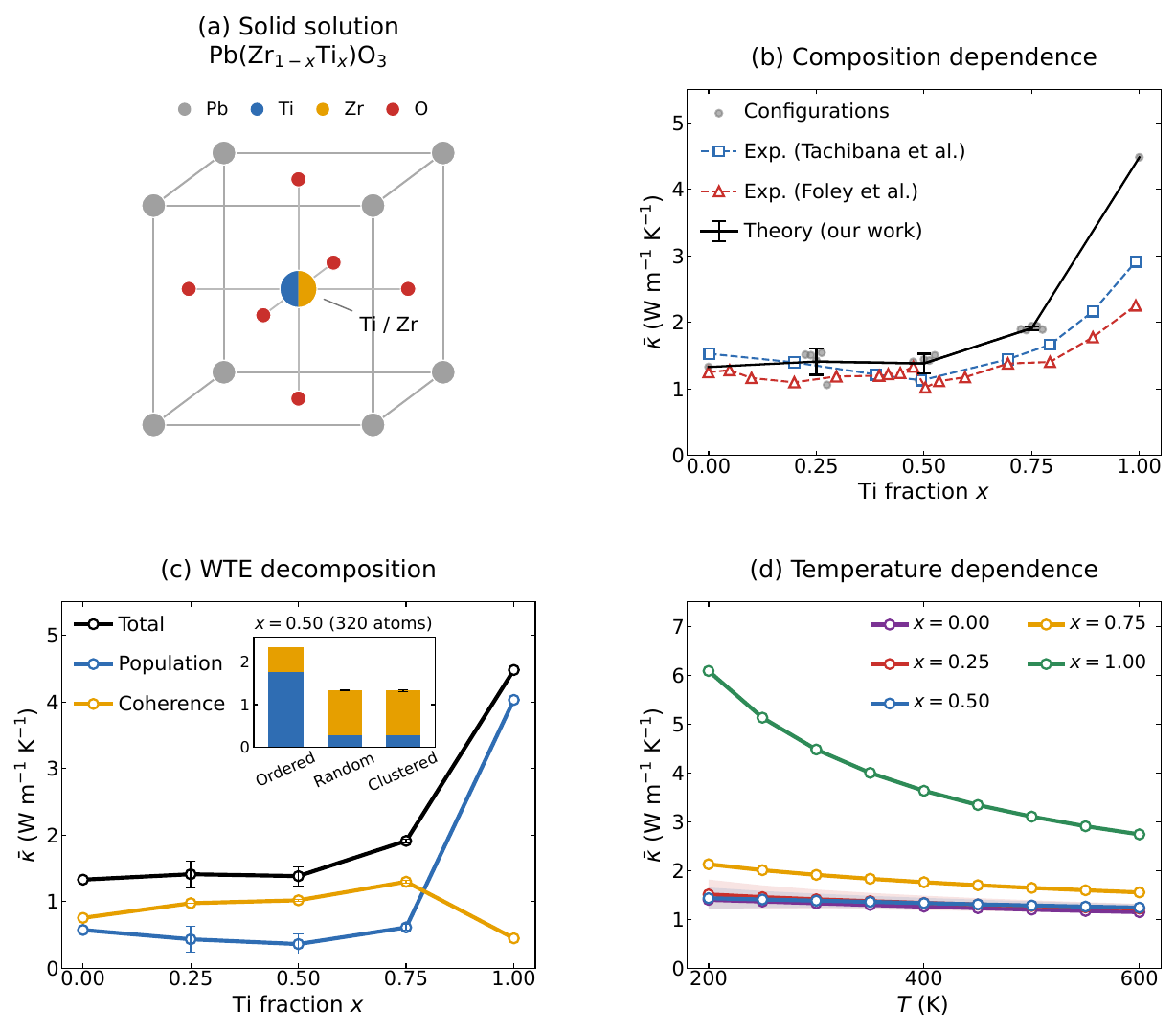}
\caption{\textbf{Wigner transport in disordered Pb(Zr$_{1-x}$Ti$_x$)O$_3$.} (a)~Schematic of the Pb(Zr$_{1-x}$Ti$_x$)O$_3$ solid solution. (b)~Composition dependence of the 300~K thermal conductivity $\bar{\kappa}$ across five independent configurations per mixed composition, compared with room-temperature experimental data for bulk ceramics (Tachibana et al.~\cite{tachibana23p101002}) and thin films (Foley et al.~\cite{foley17p205104}). (c)~WTE decomposition into population and coherence contributions at 300~K, where the inset shows ordered, random, and clustered 320-atom supercells at $x = 0.50$. (d)~Temperature dependence of $\bar{\kappa}$ from 200 to 600~K. We note that the main panels use 160-atom supercells for mixed compositions, and error bars and shading indicate standard deviation across configurations.}
\label{fig:pzt}
\end{figure}

Ferroelectric solid solutions such as Pb(Zr$_{1-x}$Ti$_x$)O$_3$ (PZT) are prime candidates for electric-field control of thermal conductivity, with promising applications in solid-state thermal switches and active thermal management~\cite{ihlefeld15p1791,liu23p1265,wehmeyer17p041304}. However, modeling their phonon transport is computationally demanding. Explicitly resolving chemical disorder requires large supercells, and the combined compositional and configurational degrees of freedom necessitate averaging over multiple configuration realizations at each composition. Here, we model $B$-site disorder in PZT using $2\times4\times4$ supercells (160 atoms; Fig.~\ref{fig:pzt}a) with the universal machine learning interatomic potential for perovskite oxides (UniPero)~\cite{wu23pL180104}. With 480 phonon branches per supercell, performing full WTE calculations across multiple disordered configurations would be prohibitively expensive on CPUs. Enabled by GPU acceleration, we sample five independent $B$-site configurations at each mixed composition ($x = 0.25$, $0.50$, and $0.75$) on a $10\times5\times5$ mesh, alongside the two endpoints: ferroelectric $P4mm$ $\mathrm{PbTiO_3}$ (5 atoms, $18^3$ mesh) and antiferroelectric $Pbam$ $\mathrm{PbZrO_3}$ (40 atoms, $12\times6\times8$ mesh).

After configurational averaging, the predicted room-temperature thermal conductivity reproduces experimental measurements on bulk PZT ceramics and thin films remarkably well (Fig.~\ref{fig:pzt}b)~\cite{tachibana23p101002,foley17p205104}. The configuration-averaged thermal conductivity $\bar{\kappa}$ remains low and varies only weakly across $x = 0$--$0.75$, before rising sharply to $4.48~\text{W m}^{-1}\text{K}^{-1}$ in ferroelectric $\mathrm{PbTiO_3}$ ($x = 1.00$). Specifically, $\bar{\kappa}$ evolves from $1.33~\text{W m}^{-1}\text{K}^{-1}$ in antiferroelectric $\mathrm{PbZrO_3}$ ($x = 0.00$) to $1.41 \pm 0.20$, $1.38 \pm 0.14$, and $1.91 \pm 0.03~\text{W m}^{-1}\text{K}^{-1}$ at $x = 0.25$, $0.50$, and $0.75$, respectively. Our defect-free calculations overestimate experiment primarily at the $\mathrm{PbTiO_3}$ endpoint, as extrinsic scattering present in real samples is not included. Notably, the configuration-to-configuration variation at $x = 0.25$ and $0.50$ ($\pm 0.14$--$0.20~\text{W m}^{-1}\text{K}^{-1}$) is much larger than the difference between their mean values, suggesting that relying on a single configuration could easily obscure the compositional trend.

The Wigner decomposition reveals the microscopic origin of this transport behavior (Fig.~\ref{fig:pzt}c). Across the entire range $x \le 0.75$, the wave-like coherence channel actually dominates over the conventional particle-like population contribution, accounting for 56.8\% of $\kappa$ in $\mathrm{PbZrO_3}$ and 68--74\% of $\bar{\kappa}$ in the three disordered mixtures, compared with only 10.0\% in ordered $\mathrm{PbTiO_3}$. 
To examine the effect of $B$-site atomic arrangement, we further test 320-atom supercells at $x = 0.50$ on a $5^3$ mesh (Fig.~\ref{fig:pzt}c, inset). The ordered supercell exhibits population-dominated transport ($2.35~\text{W m}^{-1}\text{K}^{-1}$, 25\% coherence), whereas random ($1.34 \pm 0.02~\text{W m}^{-1}\text{K}^{-1}$) and clustered ($1.33 \pm 0.03~\text{W m}^{-1}\text{K}^{-1}$) configurations yield nearly identical thermal conductivities and closely agree with the 160-atom result.

The contrast between population- and coherence-dominated transport is further reflected in the temperature dependence between 200 and 600~K (Fig.~\ref{fig:pzt}d). Whereas ferroelectric $\mathrm{PbTiO_3}$ exhibits the typical crystalline $\sim1/T$ decay from 6.09 to $2.74~\text{W m}^{-1}\text{K}^{-1}$, compositions with $x \le 0.75$ display nearly temperature-independent thermal conductivity. Recently, such temperature-invariant heat conduction has been uncovered in structurally complex crystals and strongly anharmonic ferroelectrics, and is attributed to the propagation-tunneling-invariant (PTI) mechanism, in which the decreasing particle-like population channel and the increasing wave-like coherence channel mutually compensate upon heating~\cite{simoncelli25pe2422763122,zhou25p134307}. Our results demonstrate that chemically disordered solid solutions can likewise realize this unique PTI mechanism.

Performing such extensive 160-atom WTE calculations across multiple compositions, configurations, and temperatures is made practical by GPU acceleration and branch blocking. On a single A100 GPU with a $10\times5\times5$ mesh, each 300~K calculation completes in 17.5--34.4~min with peak GPU memory bounded within 12.0--14.5~GiB. For comparison, an extrapolated 64-core CPU timing for a single 160-atom $x = 0.50$ configuration reaches $\sim$247~h, versus 32.4~min on one A100.
By reusing the temperature-independent three-phonon interactions across all nine temperatures, each full temperature sweep takes 21.8--41.8~min, incurring only $\sim$25\% overhead relative to a single-temperature run. Scaling further to the 320-atom supercells on a $5^3$ mesh, a single A100 finishes each 300~K run in 84.5--88.7~min using 34.2~GiB of memory, whereas the same calculation is estimated to require $\sim$1000~h on 64 CPU cores.

\clearpage
\section{Discussion}
Building on the substantial speedup achieved by \texttt{phono3py-gpu} for thermal conductivity calculations, we suggest two promising directions to further expand the scalability and physical scope of this framework.
First, further optimizing FC3 storage is essential for scaling to even larger supercells. Even when MLIPs accelerate force evaluations, a compact double-precision FC3 tensor still requires $216 N_{\mathrm p} N_{\mathrm s}^{2}$ bytes, where $N_{\mathrm p}$ and $N_{\mathrm s}$ are the numbers of atoms in the primitive cell and FC3 supercell, respectively. For example, a $4\times4\times4$ FC3 supercell of 72-atom pentacene occupies 307.5~GiB in uncompressed double-precision format. Exploiting the spatial locality of anharmonic interactions through sparse FC3 representations, as implemented in $\kappa$ALDo~\cite{barbalinardo20p135104}, offers a direct route to reduce this memory footprint; extending \texttt{phono3py-gpu} to operate directly on sparse FC3 tensors would substantially improve scalability for extended supercells.

Second, extending the physical scope beyond static third-order anharmonicity is essential for strongly anharmonic materials at elevated temperatures. Temperature-dependent effective force constants from methods such as TDEP~\cite{hellman11p180301,hellman13p104111} or ALAMODE~\cite{tadano14p225402} can already be used directly with \texttt{phono3py-gpu} at each temperature once converted into compatible \texttt{phono3py} formats. In the longer term, a four-phonon scattering solver could pair the GPU batching and dynamic scheduling strategies developed here with sparse fourth-order force constants and stochastic sampling of scattering processes.

\section{Conclusion}
We have developed \texttt{phono3py-gpu}, a drop-in GPU plugin that brings accelerated Boltzmann and Wigner phonon thermal transport into the standard \texttt{phono3py} workflow. To achieve consistently high performance across disparate crystal sizes, the plugin introduces an adaptive execution strategy that combines triplet batching to saturate GPU compute on small unit cells, branch blocking to reduce intermediate memory on large cells, and dynamic $\mathbf{q}$-point scheduling to balance workloads across multiple GPUs. These algorithmic improvements deliver order-of-magnitude speedups over multi-core CPU baselines while keeping device memory tightly bounded for large supercells and maintaining tight numerical agreement with CPU reference implementations.
By substantially accelerating the transport solver, \texttt{phono3py-gpu} makes previously prohibitive Wigner transport calculations routine for large, complex crystals. As demonstrated here, it enables dense-mesh, multi-temperature studies of large organic molecular semiconductors, as well as explicit configurational and temperature sampling in chemically disordered Pb(Zr$_{1-x}$Ti$_x$)O$_3$ supercells. Overall, \texttt{phono3py-gpu} bridges the gap between rapid machine-learning force-constant generation and predictive thermal transport modeling for both high-throughput screening and complex crystals.

\begin{acknowledgments}
Computational resources were provided by the Open Source Supercomputing Center of Scientific Advanced Intelligence (S-A-I).
\end{acknowledgments}

\section*{Data Availability}
The \texttt{phono3py-gpu} plugin is openly available on \href{https://github.com/MoseyQAQ/phono3py-gpu}{GitHub}. All benchmark datasets and interatomic potentials used in this work are publicly available from their original sources.

\bibliography{ref}

\end{document}